\documentclass[pdflatex,sn-apa]{sn-jnl}

\usepackage{graphicx}%
\usepackage{multirow}%
\usepackage{amsmath,amssymb,amsfonts}%
\usepackage{amsthm}%
\usepackage{mathrsfs}%
\usepackage[title]{appendix}%
\usepackage{xcolor}%
\usepackage{textcomp}%
\usepackage{manyfoot}%
\usepackage{booktabs}%
\usepackage{algorithm}%
\usepackage{algorithmicx}%
\usepackage{algpseudocode}%
\usepackage{listings}%
\usepackage{comment}%

\theoremstyle{thmstyleone}%
\theoremstyle{thmstyletwo}%

\theoremstyle{thmstylethree}%

\begin{document}

\title{Social but Not Too Social: What Robots Reveal About the Gating of Human Social Behavior}


\author*{\fnm{Rebecca} \sur{Ramnauth}*} \email{rebecca.ramnauth@yale.edu}

\author{\fnm{Brian} \sur{Scassellati}}

\affil{\orgname{Yale University}, \city{New Haven}, \state{CT} \postcode{06511}, \country{USA}}


\abstract{Humans readily extend familiar social behaviors to technological systems. However, three decades of research in human-robot interaction suggest that robots may be particularly effective at eliciting these behaviors precisely because they are ``social but not too social.'' Robots can elicit social behaviors less readily expressed with human partners, including behaviors they neither demonstrate nor explicitly teach, behaviors directed toward other people, and behaviors whose expression outlasts the robot's presence. These effects are not consistently reproduced by other technological modalities. We propose an interactional gating hypothesis whereby robots selectively recruit processes underlying human social behavior while modulating the conditions that regulate their expression. This account distinguishes the possession of social capacities from their behavioral expression. We outline four testable propositions and an interdisciplinary research agenda, with implications for understanding the mechanisms underlying human social behavior, assessing social capacities, and designing robots and supports that facilitate their expression.}

\keywords{human-robot interaction, social cognition, 
behavioral regulation, physical embodiment, interactional gating}



\maketitle

\section{Introduction}
Thirty years ago, Reeves and Nass introduced the \textit{Media Equation}, demonstrating that humans respond to computers, television, and other media according to many of the same social and psychological principles that govern human interaction \citep{reeves1996media}. People exhibit politeness, reciprocity, and other interpersonal conventions toward technological systems, even when they recognize that these systems possess neither minds nor intentions \citep{nass1994computers,nass2000machines}. It was therefore unsurprising that robots---which can share physical space, and exhibit autonomous movement, behavioral contingency, and other socially meaningful cues---could recruit many of the same social responses ordinarily elicited by humans.

However, research in human–robot interaction revealed that not all aspects of human social interaction are recruited to the same extent by robots. For example, in robot-mediated English-language tutoring, children were willing to attempt unfamiliar expressions and risk making mistakes, despite the anxiety that often accompanies speaking in front of other people \citep{leyzberg2012physical}. Similarly, adults reported feeling less socially judged when interacting with robotic rather than human service providers in potentially embarrassing situations \citep{howley2014effects}. These observations suggest that robots can recruit familiar social responses without necessarily imposing the interpersonal demands that ordinarily accompany them. In this sense, robots may be particularly effective at facilitating human social behavior because they are social but not too social.

\begin{figure}[t]
    \centering
    \includegraphics[width=\linewidth]{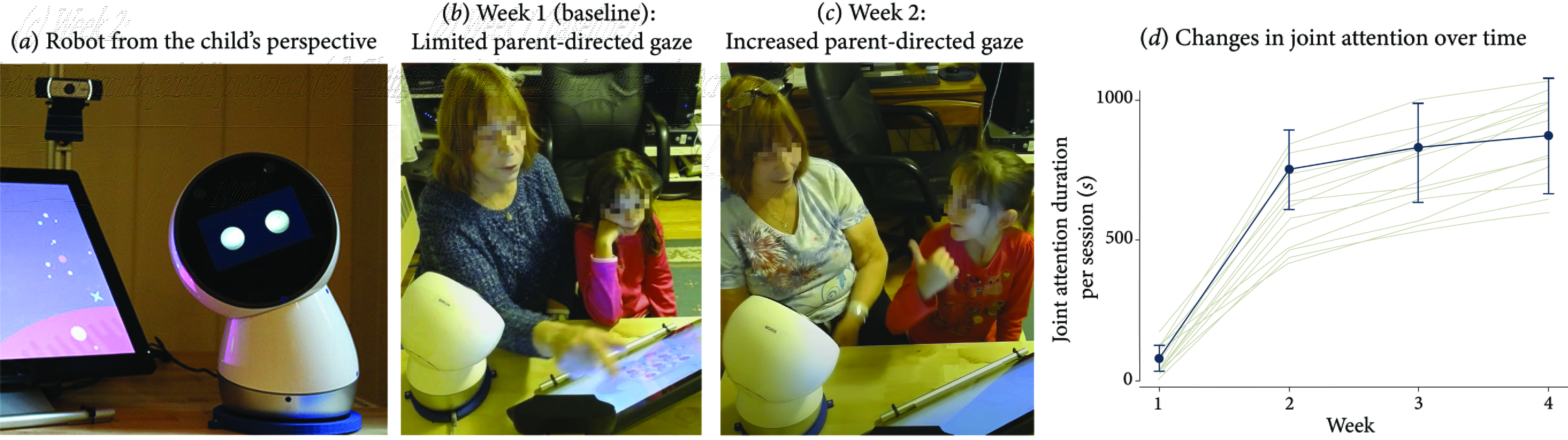}
    \caption{
    \textbf{Rapid emergence of human-directed social behavior during robot-mediated interaction.} (A) A visually and behaviorally minimalist robot used in a 30-day, in-home autism intervention \citep{scassellati2018improving}. The robot lacks pupils, distinctive facial features, and limbs for pointing. (B–C) Representative observations of parent-directed gaze during the first and second weeks of the intervention. (D) Longitudinal changes in joint attention, with cumulative duration per session increasing by more than 500\% by the second week \citep{ramnauth2025gaze}. Gray lines represent individual participant trajectories. Despite the robot's limited repertoire of social cues, substantial changes in human-directed social behavior emerged within a remarkably short period.
    }
    \label{fig:asd-example}
\end{figure}

Perhaps the most pronounced and extensively studied examples of this phenomenon have emerged from research on robots for autism therapy. Over the past 25 years, more than 300 studies have investigated the use of robots to support individuals with autism \citep{ramnauth2026robots}. Across this literature, children did not merely attend to or play with robots; they exhibited social behaviors presumed to be limited or ``in deficit''---the very behaviors traditional interventions sought to cultivate. In controlled experiments, just six minutes of interaction with a nonverbal robotic dinosaur elicited more speech directed toward a nearby adult than interactions with either a human partner or a touchscreen game \citep{kim2013social, kim2012bridging}. In other studies, substantial increases in human-directed joint attention emerged within mere weeks of robot-mediated interaction (Fig. \ref{fig:asd-example}).

These effects are not exclusive to autism; observations from developmental, educational, and collaborative robotics suggest that robots can alter the expression of social behavior across markedly different populations and interactional contexts (see reviews by \citealp{flatebo2024social, belpaeme2018social, weisswange2026design, nichol2024exploring}). 

Several features of this phenomenon warrant particular attention. Why do some social behaviors emerge rapidly with robots, rather than through gradual instruction or practice? Why can robots elicit behaviors they neither demonstrate nor explicitly teach, including behaviors directed toward other people? Why can their expression sometimes outlast the robot's presence? Though virtual characters and disembodied agents can reproduce many of the social properties of robots, why are their effects on human social behavior not consistently equivalent? 

In this Perspective, we propose that robots can selectively recruit processes underlying human social behavior while modulating the conditions that regulate their expression. We examine the empirical evidence motivating this interactional gating hypothesis, consider its relationship to existing explanations, and outline an interdisciplinary research agenda for determining why and under what conditions robots alter social behavior among humans.

\section{From Social Attribution to Social Facilitation} \label{sec:background}

Several decades of research have established that humans readily extend social behaviors to non-human entities. However, not all of the social effects in human-robot interaction are equally well explained by this literature. We distinguish five observations, each placing progressively greater constraints on a satisfactory explanation of the phenomenon. 


\textbf{Robots elicit social behaviors that are less readily expressed with human partners.} 
For instance, children with autism have demonstrated greater responsiveness to joint attention bids from a robot than from a human partner \citep{kumazaki2018impact}. Differences have also been observed in more elementary processes supporting social coordination. Pierno et al. (\citeyear{pierno2008robotic}) found that observing robotic arm movements facilitated subsequent movements in children with autism, whereas observing equivalent human movements did not produce the same facilitation. These findings suggest that robots can elicit social behaviors less readily expressed with human partners, sometimes on remarkably short timescales. For example, gains typically requiring months of conventional autism intervention emerged within two weeks of robot-mediated interaction (\citealt{ramnauth2025gaze}; Fig. \ref{fig:asd-example}). 

\textbf{The social effects of robots are not consistently reproduced by other artificial agents.}  If the preceding observations were attributable simply to interacting with a non-human entity, comparable effects might be expected from virtual characters, interactive media, or disembodied conversational systems. Although these technologies can elicit social responses, their effects are not always equivalent to those of physically present robots. Adults have been found to afford greater personal space to a robot and comply more readily with its requests when it is physically present than when the same robot is presented through live video \citep{bainbridge2011benefits}. Reviews comparing physically co-present robots with virtual and remotely presented agents have documented advantages of physical co-presence across several behavioral and interpersonal measures \citep{li2015benefit, deng2019embodiment}. More directly, the introduction of a physically embodied robot into a shared parent–child activity produced greater mutual gaze and positive affect between the two humans than a tablet-based representation of the robot \citep{gvirsman2026comparison}. Such advantages are not universal; some social behaviors are elicited comparably by robots and virtual agents \citep{kumazaki2018impact, seaborn2023voice}. Nevertheless, the differences observed across modalities suggest that the capacity to evoke social responses alone is insufficient to explain the effects of physically present robots.

\textbf{Robots elicit social behaviors that they do not themselves demonstrate.} More difficult to reconcile with conventional accounts of social learning are instances in which robots elicit behaviors that are absent from their own behavioral repertoire. As illustrated by the Pleo example, preliminary observations indicated increased human-directed eye contact following interaction with a robot incapable of producing human-like mutual gaze \citep{kim2012bridging}. A related dissociation was observed in developmental research involving an embodied robot and a virtual signing character, in which infants directed communicative behaviors toward the robot despite the virtual character providing the linguistic content \citep{scassellati2018teaching}. In these instances, the social behaviors exhibited by participants cannot be explained solely as reproductions of the robot's behavior. Rather than introducing a previously absent behavior through demonstration, robots may establish conditions that enable behaviors already within an individual's repertoire to be expressed. 

\textbf{Robots alter social interactions between other humans.} The social effects of robots extend beyond interactions with the robots themselves. Early studies in autism robotics documented instances in which robots served as social mediators, eliciting shared attention and communication between children and nearby adults or peers (\citealp{dautenhahn2003roles, robins2005robotic, kim2013social}, and as reviewed in \citealp{ramnauth2026robots}). This phenomenon is observed outside of explicitly therapeutic and developmental contexts. In collaborative activities involving adults, robots expressing vulnerability increased conversation among human group members and contributed to a more positive group experience \citep{traeger2020vulnerable}. Similarly, replacing a tablet-based character with its physically embodied robotic counterpart increased mutual gaze and positive affect between parents and toddlers \citep{gvirsman2026comparison}.  
In both cases, the relevant unit of analysis extended beyond the human–robot dyad to encompass the broader social environment in which the robot participates. 

\textbf{Changes in social behavior can outlast the robot's presence.} Following a brief interaction with a robot, children with autism demonstrated greater responsiveness to joint attention bids from a human partner than they had before the interaction \citep{kumazaki2018impact}. Following longer-term, in-home robot interventions, improvements in joint attention have also been observed during assessments conducted in the absence of the robot (\citealp{scassellati2018improving}; \citealp{ramnauth2025gaze}; Fig. \ref{fig:asd-example}). Although these findings may reflect learning, practice, reinforcement, priming, or other mechanisms discussed in Sec. \ref{sec:existing-hypotheses}, the rapid onset and subsequent persistence of some effects suggest that robot-mediated interactions may have fundamentally altered the conditions governing the expression of social behavior.

Taken together, these observations reveal a distinction between the capacity of robots to evoke social responses toward themselves and their capacity to alter the expression of human social behavior more broadly. A satisfactory explanation must account for why robots can elicit behaviors that are less readily expressed with human partners, why these behaviors need not be demonstrated by or directed toward the robot, why their expression can outlast the robot's presence, and why comparable effects are not consistently reproduced by other artificial agents. 

\section{Why Existing Explanations Fall Short} \label{sec:existing-hypotheses}


Several hypotheses have been advanced for the effectiveness of robots in eliciting and sustaining human social behavior (e.g., \citealp{scassellati2018improving, cabibihan2013robots, ramnauth2026robots}). Many of these hypotheses are compelling, and several have received empirical support under controlled experimental conditions. However, they differ considerably in what they attempt to explain. Some identify properties that make robots attractive or accessible interaction partners; others invoke established psychological mechanisms through which the presence of another entity can influence behavior. Few have been evaluated against the broader set of observations outlined in the preceding section. \\

\subsection{Robots as intermediate social agents} \label{sec:hyp-3.1}
One family of explanations begins from the proposition that robots occupy an intermediate position along a spectrum of agency, ranging from inanimate objects, which possess no capacity for independent action, to humans, who represent the most familiar and fully realized form of agency in social interaction. Robots may occupy a middle ground---possessing sufficient agentic properties to evoke social responses without possessing the full range of human capabilities \citep{scassellati2012robots, cabibihan2013robots}. Comparative studies involving humans \citep{kelley2021comparison}, animals \citep{kerepesi2006behavioural}, inanimate objects \citep{barber2023exploring}, screen-based avatars \citep{bainbridge2011benefits}, and disembodied agents \citep{leyzberg2012physical, wainer2006role, deng2019embodiment} can be interpreted as attempts to characterize this position. 

This account rests on two contestable assumptions \citep{ramnauth2026robots}: that ``human-likeness'' represents the upper bound of agency, and that the social evocativeness of an entity varies systematically with its position along this spectrum. 
Research underlying the \textit{Media Equation} suggests that an entity does not have to possess agency, nor necessarily be perceived as an agent, to elicit responses ordinarily associated with social interaction \citep{nass2000machines}. Even static images of eyes can influence adherence to social norms despite lacking any capacity for perception or action \citep{bateson2006cues, bateson2015watching}. 

\subsection{Perceptual simplicity, behavioral predictability, and reduced interactional demands} \label{sec:hyp-3.2}

This broader account of agency has motivated several hypotheses about which properties of robots facilitate social engagement. Human social behavior is rapid, multidimensional, and highly variable. Even a brief interpersonal exchange requires participants to interpret facial expressions, anticipate actions, coordinate the timing of responses, and infer expectations that are rarely made explicit. Robots can selectively constrain these properties through their simplified morphology, exaggerated gestures, reduced behavioral repertoires, and precisely controlled response timing.

Experimental evidence supports several of these propositions. Schadenberg et al. (\citeyear{schadenberg2021predictable}), for example, manipulated variability in robot behavior and obtained preliminary evidence that behavioral predictability helps sustain engagement among autistic children. Similarly, Kumazaki et al. (\citeyear{kumazaki2018impact}) found that children with autism responded more successfully to joint attention bids from a humanoid robot than from a human interaction partner, suggesting that differences in the complexity of the signals produced by each partner may influence the accessibility of social cues.

These explanations are particularly compelling when the outcome of interest is the interpretation of, or response to, a robot's behavior. Their explanatory reach is less clear when the relevant behavior is directed toward another person. Revisiting the earlier Pleo experiment, for instance, the adult toward whom children directed increased speech remained present across all three experimental conditions \citep{kim2013social}. The introduction of the robot did not directly simplify the adult's morphology, speech, or behavioral repertoire. Although interacting with a simpler agent might make the broader interaction easier to navigate, this requires an additional explanatory step: a reduction in the demands of interacting with one entity must somehow influence the demands or accessibility of interacting with another. Moreover, perceptual simplicity and behavioral predictability are not exclusive to robots; both can be reproduced in screen-based agents and interactive media. These properties may therefore identify important conditions for facilitating social behavior without, on their own, explaining why the effects sometimes differ across technological modalities.

\subsection{Novelty, motivation, and reinforcement} 

Another family of explanations attributes the social effects of robots to their motivational properties. Robots are often novel, engaging, and intrinsically interesting, particularly to children. Their presence may increase willingness to participate in an activity, sustain attention, or provide opportunities to embed otherwise less-preferred social interactions within a rewarding experience.

Indeed, the authors of the earlier Pleo study explicitly interpreted their findings in terms of the potential for social robots to serve as embedded reinforcers \citep{kim2013social}. A child who enjoys interacting with a robot may become more willing to communicate with an adult when that communication forms part of the robot-mediated activity. From this perspective, increased human-directed speech need not reflect the acquisition of a new social skill or even a change in the individual's ability to interact socially. It may instead reflect a change in the motivational value of expressing an existing behavior. Importantly, reinforcement does not require the robot to demonstrate the behavior being reinforced, nor are its effects necessarily confined to the robot's constant presence. Reinforcement therefore offers a plausible explanation for several of the observations we described in Sec. \ref{sec:background}. 

However, an increase in social behavior during an enjoyable activity does not, by itself, establish reinforcement as the operative mechanism. In behavioral terms, reinforcement requires that a consequence increases the subsequent probability of the behavior on which it is contingent. A robot may motivate participation without its responses functioning as reinforcers for the particular social behaviors that emerge. Distinguishing these possibilities requires identifying the relevant reinforcing consequences, their contingencies, and the behavioral changes attributable to them.

A related difficulty concerns the specificity of the effect. In the Pleo experiment, the touchscreen game also constituted an interactive, potentially rewarding activity, and relatively novel technology at the time of the study, yet did not elicit comparable levels of human-directed speech. This does not establish that the two activities were equally motivating, nor does it rule out reinforcement. It does, however, raise the question of why particular rewarding experiences increase human-directed social behavior whereas others primarily sustain engagement with the activity itself. Similarly, longitudinal studies have demonstrated that social relationships with robots can develop over periods extending well beyond an initial exposure \citep{scassellati2018improving, tanaka2007socialization, ramnauth2025fidgeting, matheus2025long}, making novelty alone an insufficient general explanation. 

\subsection{Social facilitation, inhibition, and interpersonal evaluation} 

Perhaps the most direct theoretical precedent for the phenomenon considered here comes from the literature on social facilitation. Long before the development of interactive robots, social psychologists demonstrated that the presence of another individual can alter the expression of behaviors without changing the underlying capacity to perform them. Classical accounts proposed that the presence of others increases arousal and thereby facilitates dominant or well-established responses while impairing less-established responses \citep{zajonc1965social}. Subsequent accounts emphasized evaluation apprehension, attentional conflict, and other consequences of being observed by or acting alongside another individual \citep{cottrell1968social, bond1983social, baron1986distraction}.

These mechanisms are directly relevant to human–robot interaction. Riether et al. (\citeyear{riether2012social}) compared performances on completing cognitive and motor tasks alone, in the presence of another human, or in the presence of a robot, and obtained evidence of social facilitation effects under both human and robotic presence. Psychophysiological studies have likewise demonstrated that making eye contact with a humanoid robot can elicit changes in autonomic arousal, attention, and affect resembling those produced by human eye contact \citep{kiilavuori2021making}. Robots can therefore recruit processes ordinarily associated with the presence of another person, even when participants recognize that their interaction partner is artificial.

A complementary possibility is that robots recruit some of these processes without imposing equivalent interpersonal consequences. An individual may be reluctant to speak, disclose uncertainty, or initiate interaction because doing so exposes them to judgment or negative evaluation. Artificial agents may reduce these costs. Lucas et al. (\citeyear{lucas2014s}), for example, found that participants who believed they were interacting with a computer-controlled virtual interviewer exhibited less impression management and greater willingness to disclose personal information than participants who believed the same interviewer was controlled by a human. The appearance of the virtual interviewer was held constant; what differed was participants' belief about who or what was evaluating them.


\subsection{Priming, imitation, and social learning}
Robot-mediated interactions could prime attentional coordination, reciprocity, or readiness for social engagement, even when the subsequently expressed behavior is not identical to the behavior exhibited by the robot. For instance, Pierno et al. (\citeyear{pierno2008robotic}) demonstrated that observing the movement of a robotic arm facilitated subsequent movement execution in children with autism, whereas observing human arm movements did not produce comparable facilitation. More broadly, research on behavioral mimicry has shown that aspects of an interaction partner's behavior can influence an individual's subsequent behavior without deliberate instruction or conscious imitation \citep{chartrand1999chameleon}. 

Related processes may help explain changes that extend to other people. In collaborative interactions, Traeger et al. (\citeyear{traeger2020vulnerable}) found that robots expressing vulnerability increased conversation among human group members. One plausible interpretation is that the robot established or reinforced a social norm in which uncertainty, mistakes, and self-disclosure were acceptable. The robot does not need to explicitly instruct participants to communicate more frequently for its behavior to influence their subsequent interpersonal exchanges.

Neither the emergence of unmodeled behaviors nor their persistence excludes priming or social learning as explanatory mechanisms. A priming account must, however, specify what is being primed. Whereas observing a movement may facilitate its subsequent execution, the relationship between interacting with a nonverbal robotic dinosaur and directing more speech toward another person is less apparent. Broader processes, such as the activation of social goals, shifts in interpersonal expectations, or increased readiness to engage, may account for these effects but remain to be differentiated experimentally. Given the variability and limited reproducibility of some behavioral priming effects \citep{mac2024evaluating, dai2023priming, doyen2012behavioral}, priming should be treated as a testable mechanism rather than inferred from temporal proximity alone.


\subsection{Cognitive and interactional scaffolding}
A particularly compelling explanation for the emergence of human-directed social behavior is that robots scaffold interactions that would otherwise be more difficult to navigate. Originally developed in the context of learning and problem solving, scaffolding describes how external support allows an individual to accomplish activities that would be difficult to perform independently \citep{wood1976role}. In social interactions, such support may involve clarifying expectations, organizing shared attention, regulating conversational turns, providing opportunities for communication, or reducing the number of decisions participants must make simultaneously.

Early work in robots for autism explicitly recognized this possibility by positioning robots as social mediators rather than solely as interaction partners \citep{dautenhahn2003roles, robins2005robotic, robins2004robot}. A robot that becomes the shared focus of two individuals can provide a referent around which they coordinate their attention and actions. More recent accounts have developed this proposition substantially. Ghiglino and Wykowska (\citeyear{ghiglino2026reimagining}), for example, conceptualize socially assistive robots as adaptive cognitive partners capable of supporting attention, social learning, motivation, socioemotional regulation, and the eventual transfer of behaviors to human interaction.



A remaining question is whether robots facilitate social behavior primarily by providing external structure or whether interacting with a robot can also change an individual's subsequent readiness to participate socially. These possibilities are not mutually exclusive. A scaffold may initially organize an interaction and, through repeated successful exchanges, alter participants' expectations, affective states, or acquired skills. However, they imply different mechanisms and potentially different temporal dynamics. If an increase in social behavior depends principally on opportunities and structure supplied by a robot, removing that structure should substantially reduce the effect, unless learning has occurred or aspects of the structure remain. If robot-mediated interaction also changes the conditions governing an individual's behavioral expression, some effects may extend to situations in which the original scaffold is no longer available.

Kumazaki et al. (\citeyear{kumazaki2018impact}), for example, observed changes in responsiveness to joint attention bids from a human partner following a brief interaction with a robot. Similarly, improvements in human-directed joint attention following longer-term robot interventions have been observed during assessments conducted in the absence of the robot \citep{scassellati2018improving}. Neither finding establishes a regulatory mechanism distinct from scaffolding or learning. They do, however, motivate experiments examining whether changes in behavioral expression can be dissociated from the immediate structure and opportunities provided by the robot.

\subsection{From properties of robots to conditions of social expression} \label{sec:hyp-3.7}
In all, existing explanations offer considerable insight into the effects of robots on human social behavior. Social attribution explains why artificial entities can recruit social responses; perceptual simplicity and predictability explain why particular interactions may be more accessible; motivation and reinforcement explain why individuals may become more willing to participate; social facilitation and priming explain how the presence of an entity can influence the expression of existing behaviors; and scaffolding explains how robots can organize interactions between people. 

The challenge here is not that these candidate explanations are incompatible with the observed phenomenon (Sec. \ref{sec:background}). Rather, they identify different properties and processes without yet establishing how those properties and processes jointly determine the expression of social behavior. An individual may find a robot engaging without becoming more socially expressive, experience an interaction as predictable without initiating communication, or receive substantial scaffolding without subsequently expressing the supported behavior independently. Conversely, a robot with relatively little social sophistication may elicit behaviors that it neither models nor explicitly prompts, including behaviors directed toward other people.

This suggests that the critical inquiry is less which individual property of a robot produces the effect, and more what the combination of these properties changes about the conditions under which human social behavior is expressed. A more complete account must distinguish the capacities an individual possesses from the processes that recruit, constrain, and regulate their expression within a particular social environment. 

\section{Towards a New Hypothesis}
The preceding observations suggest that understanding the social effects of robots requires distinguishing between the processes through which social behavior is recruited and those through which its expression is regulated. 

Ordinarily, these processes are closely intertwined. The presence of another person may recruit attention, evoke expectations of reciprocity, and motivate communication, while simultaneously introducing uncertainty, perceptual and cognitive demands, and the possibility of interpersonal evaluation. In short, the same social environment that recruits a behavior may therefore also constrain its expression. A student who confidently knows the answer to a question, for example, may still hesitate to respond in front of a class. Such differences in behavioral expression do not necessarily reflect changes in what the individual knows or can do; they can instead arise from changes in what the interaction demands, what it affords and what the individual expects to happen next.

We propose an \textbf{interactional gating hypothesis}: robots can facilitate the expression of human social capacities by recruiting processes underlying social engagement while selectively modifying the conditions that regulate their behavioral expression. The term \textit{gating} captures the distinction between possessing a social capacity and expressing that capacity under particular interactional conditions. Rather than situating robots along a spectrum of agency (Sec. \ref{sec:hyp-3.1}) or delineating specific properties of robotic design (Sec. \ref{sec:hyp-3.2}--\ref{sec:hyp-3.7}), this hypothesis locates the explanatory mechanism within the human processes that robots recruit and regulate. 

\subsection{Testable Components of the Proposed Hypothesis}
The hypothesis rests on four propositions about human social cognition, each yielding falsifiable predictions that can be investigated experimentally.

First, recognizing an entity as a social agent does not need to recruit the full complement of processes ordinarily associated with human interaction. Indeed, infants as young as 18 months can follow a robot's gaze after observing it participate in contingent social interaction \citep{meltzoff2010social}. This suggests that establishing the robot as a socially relevant agent may be an important antecedent to recruiting particular social processes. As a testable proposition, if social processes are selectively recruitable, manipulating the attributed capabilities of a robot already recognized as a social agent should differentially influence the recruitment of particular social processes. 

Second, the processes that recruit social behavior and those that regulate its expression are partially separable. Human interaction ordinarily recruits both: the presence of another person may evoke social attention and motivation while simultaneously introducing perceptual demands, uncertainty, and interpersonal evaluation that constrain behavioral expression. Robots may selectively recruit the former while attenuating the latter. Consequently, behaviors that are less readily expressed during human interaction may emerge in the presence of a robot without requiring the acquisition of a new social capacity or the demonstration of that behavior by the robot. 


Third, the entity that modifies the conditions governing social expression does not always need to be the recipient of the resulting behavior. If a robot alters processes that regulate an individual's social behavior more broadly, rather than those specific to interaction with the robot, the effects may naturally extend to other people within the surrounding environment. The robot may therefore facilitate human–human interaction without explicitly directing, modeling, or participating in the behaviors that emerge.

\begin{figure}[t]
    \centering
    \includegraphics[width=\linewidth]{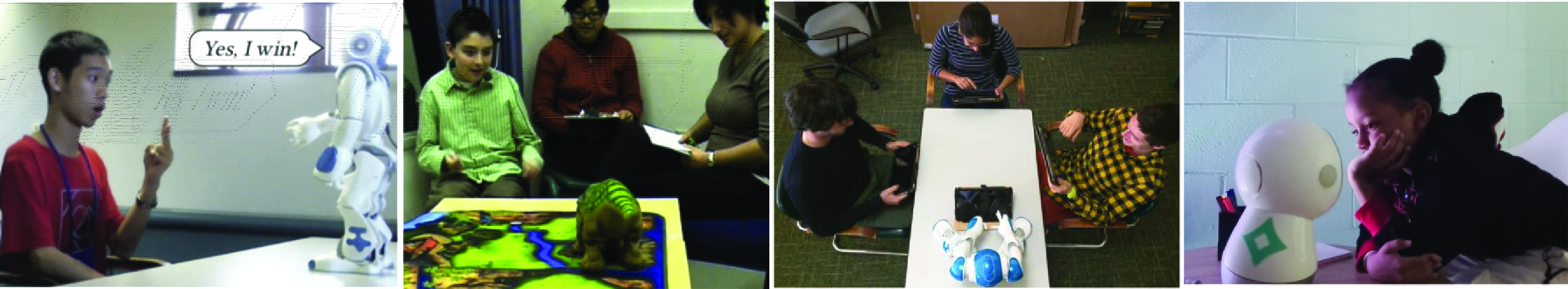}
    \caption{
    Example studies that motivate the interactional gating hypothesis (A--D, from left to right). (A) Social norm violations by robots elicited immediate emotional responses without necessarily increasing subsequent attributions of agency \citep{yasuda2020perceived}. (B) Children with autism expressed social behaviors more readily during interactions with a nonverbal robotic dinosaur than with human or touchscreen partners \citep{kim2013social}. (C) Robotic expressions of vulnerability increased conversation among human group members \citep{traeger2020vulnerable}. (D) Robot-mediated de-escalation in schools facilitated emotional and behavioral regulation among students that persisted beyond the robot's presence \citep{ramnauth2025fidgeting}. These observations motivate four proposed dissociations underlying interactional gating: between social recruitment and agency attribution, recruitment and regulation, the source and recipient of social behavior, and behavioral expression and the continued presence of its eliciting stimulus.}
    \label{fig:sns-example}
\end{figure}

Fourth, changes in the regulation of social expression do not need to be temporally bound to their source. If interaction with a robot alters attentional, affective, or anticipatory states, these changes may continue to influence social behavior after the robot is removed, independently of durable skill acquisition.

We hypothesize that robots are particularly effective at modulating these processes because they combine physical participation in the human social environment with selective control over the properties through which social processes are recruited. Unlike human partners, robots can selectively reproduce socially consequential cues and contingencies without necessarily reproducing the full demands of human interaction. Unlike many other artificial agents, they can do so while physically participating in the environment in which human social behavior occurs.

Importantly, interactional gating does not preclude reinforcement, priming, or the other mechanisms discussed in Sec. \ref{sec:existing-hypotheses}. Rather, it reframes a longstanding question in human-robot interaction from ``what makes robots effective social agents?'' to ``what makes robots effective modulators of human social behavior?'' In doing so, the hypothesis offers a unified explanatory framework for the seemingly disparate observations outlined in Sec. \ref{sec:background}.

\subsection{An Interdisciplinary Research Agenda}
Our proposed hypothesis also invites a shift in how social behavior is studied, interpreted, and supported across disciplines. If robots can selectively recruit and regulate the processes underlying human social behavior, they offer not just a means of facilitating social interaction but also an experimental instrument for investigating its underlying mechanisms.

Human interaction ordinarily recruits multiple social processes simultaneously, making their individual contributions to behavioral expression difficult to isolate. Robots offer a means of experimentally dissociating these processes. For example, behavioral contingency, perceived evaluation, gaze, and interpersonal expectations could be manipulated independently while measuring their effects on spontaneous social behavior. Such experiments could establish which processes are necessary or sufficient to elicit particular social behaviors, whether their effects are additive or interactive, and whether the processes recruited by one entity influence behavior directed toward another.


If particular behaviors emerge when the conditions of interaction are modified, their absence under conventional assessment conditions may provide an incomplete account of an individual's capacities. Systematically varying interactional conditions could help distinguish capacities that have not yet been acquired from those that are available but less readily expressed. This distinction could inform both the interpretation of social assessments and the selection of appropriate supports, shifting some intervention objectives from acquiring new skills toward establishing conditions that enable the expression of existing ones.

For robotics and assistive technologies, the hypothesis challenges the assumption that increasing the social sophistication of a robot necessarily improves its effectiveness. Rather than designing robots to reproduce increasingly comprehensive forms of human social behavior, researchers could investigate which combinations of robotic properties selectively recruit social processes while modulating the demands associated with their expression. Robot effectiveness could consequently be evaluated not only through the quality of human–robot interaction, but also through the quality and accessibility of human–human interaction that the robot enables.



\section{Conclusion}
Three decades of research following the \textit{Media Equation} \citep{reeves1996media} have established that humans extend familiar social responses to technology. In this Perspective, we have examined what differences in the expression of these responses during robotic interaction reveal about human social cognition. The proposed interactional gating hypothesis provides a unified, testable framework for investigating how social processes are selectively recruited and how their behavioral expression is regulated. In doing so, we position robots as experimental instruments for advancing our understanding of the mechanisms governing human social behavior. 

\end{document}